\documentclass[10pt,a4paper,twocolumn]{extarticle}

\usepackage[utf8]{inputenc}
\usepackage[T1]{fontenc}
\usepackage{lmodern}
\usepackage{amsmath,amssymb,amsfonts,amsthm}
\usepackage{mathtools,bm}
\usepackage{graphicx}
\usepackage{geometry}
\usepackage{setspace}
\usepackage{caption}
\usepackage{subcaption}
\usepackage{float}
\usepackage{truncate}
\usepackage{booktabs,longtable,array}
\usepackage{siunitx}
\usepackage{microtype}
\usepackage{xcolor}
\usepackage{algorithm}
\usepackage{algpseudocode}
\usepackage[numbers,sort&compress]{natbib}
\usepackage{hyperref}

\newcommand{\Ne}{N_e}
\newcommand{\Ni}{N_i}
\newcommand{\Nz}{N_0}
\newcommand{\Nd}{N_d}
\newcommand{\kb}{k_B}
\newcommand{\Eh}{E_{\mathrm H}}

\hypersetup{
    colorlinks=true,
    linkcolor=blue,
    citecolor=blue,
    urlcolor=blue
}

\allowdisplaybreaks

\title{Beyond Dust-Grain Charging: 
Exchange--Correlation Effects and Charge Redistribution in Quantum Dusty Plasmas}
\author{
Muhammad Farooq\textsuperscript{1,2,*},
Awais Ahmed\textsuperscript{2},
Muhammad Mubashir Israr\textsuperscript{2}
\\[8pt]
\small \textsuperscript{1}Normandie Universit\'e,
ENSICAEN, UNICAEN, CNRS, CRISMAT,
14000 Caen, France
\\[5pt]
\small \textsuperscript{2}Department of Physics,
Air University, 44000 Islamabad, Pakistan
\\[5pt]
\small \textsuperscript{*}Corresponding author:
\texttt{muhammad.farooq@ensicaen.fr}
}

\date{\today}

\begin{document}

\twocolumn[
\begin{@twocolumnfalse}
\maketitle
\begin{abstract}
In Quantum dusty plasmas, realizing the importance of electronic interactions for understanding dust-grain charging is a fundamental issue. In this work, we extend self-consistent equilibrium model of dust-grain charging by including exchange and correlation contributions in electronic chemical potential. We consider three limiting regimes for strongly degenerate electrons: low-density Wigner-crystal limit, high-density spin-unpolarized and high-density fully spin-polarized electron gas. Our analytical and numerical investigations show that along with a clear difference in electronic interactions, normalized dust-grain potential remains the same in considered three regimes, whereas electronic density response reverses its sign between low-density and high-density regimes. The physical origin of this behavior corresponds to electronic stiffness. Due to Exchange-correlation, density and charging corrections are linear and quadratic functions of dust-loading parameter $h$, respectively. Moreover, in the low-density regime, the separation of nonlinear folds is proportional to $h^{1/2}$ which we get by auxiliary exchange-correlation strength. Our results show that only equilibrium dust potential is not enough to characterize the effects of electronic interactions. These findings allow to provide a theoretical foundation for understanding the connection between many-body interactions and charge redistribution in quantum dusty plasmas, as well as for developing more comprehensive charging models.
\end{abstract}
\vspace{5mm}
\end{@twocolumnfalse}
]

\section{Introduction}

The presence of charged dust particles in plasma not only change its electrostatic properties, rather it give rise to such a collective phenomena which is not present in conventional electron-ion plasmas. After the observation of the structure of Saturn rings through Voyager spacecraft \cite{smith1982}, scientific interest in dusty plasmas rose, which are present in planetary magnetospheres, interstellar clouds and comet tails \cite{goertz1989,mendis1994,horanyi1996}. These systems also have applications in laboratory discharges and semiconductor processing \cite{merlinogoree2004,merlino2021,chutia2021}. The experimental observations of Coulomb crystals in dusty plasmas further clarified the importance of collective interactions \cite{chulin1994,chu1994}. For understanding these interactions, determining equilibrium charge of dust grains holds fundamental importance, which depends on the processes like electron-ion collection, photoelectric emission and secondary electron emission \cite{whipple1981,shuklamamun2002,shuklaeliasson2009}. In the non-presence of emission processes, equilibrium charging is determined by the balance of electron and ion currents, which was theoretically found by Mott-Smith \textit{et al.} \cite{mottlangmuir1926}. After-investigations have shown that neighboring dust grains and energetic electrons also affects grain charging \cite{barkan1994,walch1995}. Havnes \textit{et al.} \cite{havnes1987} established a connection between dust-cloud potential and individual grain potential, whereas observations of Saturn E-ring and Enceladus by Cassini spacecraft have shown the importance of electron depletion in charging of dust particles \cite{wahlund2009,morooka2011,farrell2009}.

Classical plasma theory becomes insufficient when thermal de Broglie wavelength of electrons is comparable to distances between them, due to which we need to incorporate quantum statistics. In Quantum hydrodynamic (QHD) models \cite{haasmanfredi2000,manfredihaas2001,haas2003,haas2005,haasbook2011,manfredi2005,michta2015,moldabekov2018}, exchange and correlation effects are also important with quantum statistical pressure in order to determine electronic response. The theoretical description of these effects \cite{dirac1930,gellmann1957,hohenberg1964,kohnsham1965,ceperley1980,pz1981,perdew1992} depends upon electronic density and spin polarization. Kinetic energy dominates in high-density limit ($r_s\to0$) \cite{loosgill2011}, whereas Coulomb interactions dominate in low-density limit ($r_s\to\infty$) and uniform electron gas approximates to Wigner crystallization \cite{drummond2004,loosgill2016}. The effects of different electronic interactions on different collective phenomena in Quantum plasmas are investigated in literature \cite{ourabah2013,zamanian2013,rehman2019,rehman2023}. Rehman \textit{et al.} \cite{rehman2022} gave an equilibrium model regarding dust-grain charging using Fermi-Dirac electrons and classical ions. In this work, we extend this model by adding exchange and correlation contributions for three electronic regimes, i.e. low-density Wigner-crystal (LD), high-density spin-unpolarized (HD-SUP) and high-density fully spin-polarized (HD-FSP). Our basic aim is to understand the effect of electronic density, spin polarization and many-body interactions on charge redistribution and equilibrium dust-grain potential, and whether dust potential alone can explain the effects of electronic interactions or not.

We use $\Ne$ electron number density, $\Ni$ 
ion number density, $\Nd$ dust grain number density, reference plasma density $\Nz$ in SI units $\mathrm{m^{-3}}$. Electron charge is $-e$ and the ion charge $+e$ with $e=1.602176634\times10^{-19}\,\mathrm{C}$. Dust grain radius $a$ is defined in meters, dust grain surface potential $U$ and plasma electrostatic potential $\phi$ in volts, temperature $T$ in kelvin. We assume the condition $T_e=T_i=T$ for temperature \cite{rehman2022}. Moreover, Boltzmann constant is given by $\kb=1.380649\times10^{-23}\,\mathrm{J\,K^{-1}}$, reduced Planck constant 
$\hbar=1.054571817\times10^{-34}\,\mathrm{J\,s}$, electron mass 
$m_e=9.1093837139\times10^{-31}\,\mathrm{kg}$, ion mass 
$m_i=1.67262192595\times10^{-27}\,\mathrm{kg}$, 
vacuum permittivity 
$\varepsilon_0=8.8541878188\times10^{-12}\,\mathrm{F\,m^{-1}}$, Bohr radius $a_0=5.29177210544\times10^{-11}\,\mathrm{m}$, 
and Hartree energy $\Eh=4.359744722206\times10^{-18}\,\mathrm{J}$ is used \cite{nistcodata}. Exchange-correlation energies are converted in joules using Hartree energy $\Eh$\, whereas arguments of all exponential and logarithmic functions are dimensionless \cite{perdew1992,loosgill2016}.
\section{Model and Method}

We define physical electric field \(\mathbf E=-\nabla\phi\), fluid velocity \(\mathbf v_e\), Fermi pressure \(P_F\) (Pa), and exchange-correlation \emph{potential energy per electron} \(V_{xc}\) (J) and write the QHD \cite{rehman2022,manfredihaas2001,moldabekov2018} momentum balance equation:

\begin{equation}
m_e\Ne(\partial_t+\mathbf v_e\!\cdot\!\nabla)\mathbf v_e
=-e\Ne\mathbf E-\nabla P_F-\Ne\nabla V_{xc}.\label{eq:momentum}
\end{equation}

\noindent In a stationary inertialess local state, left-hand side vanishes. Replacing \(\mathbf E=-\nabla\phi\), we get:

\begin{equation}
0=e\nabla\phi-\frac{\nabla P_F}{\Ne}-\nabla V_{xc}
\label{eq:qhdstatic}
\end{equation}

\noindent We replace density \(\Ne=N\) \cite{moldabekov2018}. In nonrelativistic 3D ideal Fermi gas, fixed spin degeneracy is \(g=2\) (SUP) or \(g=1\) (FSP). Counting the allowed quantum states \(N=gk_F^3/(6\pi^2)\) leads to 
$k_F=({6\pi^2N}/{g})^{1/3}$ and 
$E_F(N)={\hbar^2k_F^2}/{2m_e}$.
At zero temperature, total kinetic energy per volume is \(3NE_F/5\) and pressure is \(2NE_F/5\) \cite{reif1965,manfredihaas2001}. Hence the fermi pressure can be given by:
\begin{equation}
P_F=C_gN^{5/3},\quad C_g:=\frac{\hbar^2}{5m_e}\left(\frac{6\pi^2}{g}\right)^{2/3}.
\label{eq:pressure}
\end{equation}

\noindent It is straight-forward to integrate the momentum balance equation. Using $n=N_e/N_0$ and $\psi=e\phi/(\kb T)$, 
the dimensionless electron equilibrium equation becomes:

\begin{equation}
\psi-
\frac{E_F(N_0n)-E_F(N_0)}{\kb T}
-\frac{V_{xc}(N_0n)-V_{xc}(N_0)}{\kb T}=0
\label{eq:electron_equilibrium}
\end{equation}

\noindent This gives the zero-temperature pressure closure \(T/T_F\ll1\) \cite{groth2017,karasiev2014,perrot2000}. \(\epsilon_{xc}(N)\) represents energy (J/electron) of each electron \cite{hohenberg1964,kohnsham1965,perdew1992} then \(V_{xc}\) becomes $V_{xc}(N)=\epsilon_{xc}(N)+N{{d\epsilon_{xc}}/{dN}}$. We have ${dr_s}/{dN}={r_s}/{3N}$, then by chain rule:

\begin{equation}
V_{xc}(r_s)=\epsilon_{xc}(r_s)-\frac{r_s}{3}\frac{d\epsilon_{xc}}{dr_s}.
\label{eq:vxcrs}
\end{equation}

\noindent In low-density (LD) regime, we can use Wigner-crystal energy because Coulomb interaction is much more important than electron kinetic energy. For a 3D BCC Wigner-crystal, potential is given by \cite{loosgill2016,drummond2004} with $E_H$ the Hartree Energy, $(w_0,w_1,w_2)=(-0.895930,1.325,-0.365)$, $r_s=r_{s0}n^{-1/3}$ and
$r_{s0}=(3/(4\pi a_0^3N_0))^{1/3}$ \cite{loosgill2016}:

\begin{equation}
V_{\rm WC}(n)=\Eh\left(
\frac{4w_0n^{1/3}}{3r_{s0}}
+\frac{3w_1n^{1/2}}{2r_{s0}^{3/2}}
+\frac{5w_2n^{2/3}}{3r_{s0}^{2}}
\right)
\label{eq:vwc_n}
\end{equation}

\noindent and the exchange correlation potential for low density regime can be given by:

\begin{equation}
V_{xc}^{\rm LD}(n)=V_{\rm WC}(n)-E_F(N_0)n^{2/3}
\label{eq:ldcancel}
\end{equation}

\noindent In high-density regime, exchange-correlation energy depends upon spin polarization. We consider two cases: spin-unpolarized (SUP) and fully spin-polarized (FSP), whereas in low-density Wigner-crystal limit, the effect of remains negligible. We define spin-polarization \(\zeta=(N_\uparrow-N_\downarrow)/(N_\uparrow+N_\downarrow)\) with $\zeta_{SUP}=0$ and $\zeta_{FSP}=1$, and the spin degeneracy respectively \(g=2\) and \(g=1\) at a uniform-electron-gas high-density asymptote \(r_s\to0\) \cite{gellmann1957,perdew1992,loosgill2011}. The exchange-correlation energy will be given by:

\begin{equation}
\begin{aligned}
V_{xc}^{\zeta}(n)=\Eh\Bigg[
&-\frac{4C_x\,2^{\zeta/3}n^{1/3}}{3r_{s0}}\\
&+A_\zeta\left(\ln(r_{s0}n^{-1/3})-\frac{1}{3}\right)
+B_\zeta\\
&+\frac{C_\zeta r_{s0}n^{-1/3}}{3}
\left(2\ln(r_{s0}n^{-1/3})-1\right)
\Bigg]
\end{aligned}
\label{eq:hdvxc}
\end{equation}

\noindent where the Hartree \cite{loosgill2011,perdew1992} coefficients $A_\zeta$, $B_\zeta$, $C_\zeta$ are given in Table.~\ref{tab:hdcoeff} and \(C_x=\frac{3}{4\pi}(\frac{9\pi}{4})^{1/3}\). The ion number density \cite{rehman2022,reif1965} in Maxwell--Boltzmann distribution can be given by:

\begin{equation}
y=e^{-\psi}.
\label{eq:ion}
\end{equation}

\begin{table}[htbp]
\centering
\caption{High-density correlation energy coefficients 
for SUP and FSP electron gases.}
\label{tab:hdcoeff}
\small
\begin{tabular}{lccc}
\toprule
Spin case & \(A_{\zeta}\) & \(B_{\zeta}\) & \(C_{\zeta}\) \\
\midrule
SUP (\(\zeta=0\)) & 0.03109069 & -0.046921 & 0.009229 \\
FSP (\(\zeta=1\)) & 0.01554535 & -0.025738 & 0.004792 \\
\bottomrule
\end{tabular}
\end{table}

\noindent with $y=\Ni/\Nz$. Eq.~\ref{eq:ion} shows at  $\psi=0$: $N_i=N_0$, $\psi>0$: $N_i<N_0$ and $\psi<0$: $N_i>N_0$. Now the positive current magnitudes \(I_i,I_e\) can be given by \cite{rehman2022}:

\begin{equation}
I_i=e\Ni\,\pi a^2\sqrt{\frac{\kb T}{m_i}}\left(1-\frac{eU}{\kb T}\right)
\label{eq:ii}
\end{equation}

\begin{equation}
I_e=e\Ne\,\pi a^2\sqrt{\frac{\kb T}{m_e}}\frac{1}{1+\exp[(eU-\mu)/(\kb T)]}
\label{eq:ie}
\end{equation}

\noindent For a stationary floating grain, we use the equillibrium condition \(I_i=I_e\) to get normalized current balance equation:

\begin{equation}
y(1-u)-\sqrt{\frac{m_i}{m_e}}\,\frac{n}{1+e^{u-\eta}}=0.
\label{eq:currentnorm}
\end{equation}

\noindent with $u=eU/\kb T$ and $\eta=\mu/\kb T$. Now we use capacitance-charge relation \cite{rehman2022,whipple1981} for the grain assuming an isolated sphere approximation, \(Q_d=4\pi\varepsilon_0aU\) with \(Q_d\) in coulombs, and \(a\) metres. If $N_d$ represents the dust grain density and $h=4\pi\varepsilon_0 aN_d\kb T/(e^2N_0)$ the dimensionless dust loading then the quasi-neutrality condition ($0=e\Ni-e\Ne+\Nd Q_d$) gives:

\begin{equation}
y-n+hu=0
\label{eq:neutralnorm}
\end{equation}

\noindent We can determine a relation between electron number 
density and normalized chemical potential $\eta$ using 
ideal Fermi--Dirac distribution \cite{rehman2022,reif1965,loosgill2016}:

\begin{equation}
n-D_gF_{1/2}(\eta)=0.
\label{eq:fdnorm}
\end{equation}

\noindent where

\begin{equation}
F_{1/2}(\eta)=\frac{2}{\sqrt{\pi}}
\int_0^\infty\frac{t^{1/2}}{1+e^{t-\eta}}\,dt
\label{eq:fdintegral}
\end{equation}

\noindent is the Fermi--Dirac integral of order $1/2$ \cite{reif1965}, and

\begin{equation}
D_g=\frac{g\sqrt{\pi}(2m_e\kb T)^{3/2}}
{8\pi^2\hbar^3N_0}
\label{eq:Dg}
\end{equation}

\noindent is the dimensionless density prefactor, with $g=2$
for SUP and $g=1$ for FSP. We get two 5 equations sets: for low density regime and for high density regime which are solved numerically by iterative technique.

\section{Results and Discussion}
\label{sec:results}

We study the evolution of equilibrium charging of the dust grains in three different electronic regimes: low-density (LD), high-density spin-unpolarized (HD-SUP), and high-density fully spin-polarized (HD-FSP). Density parameter in LD regime is varied between $110\leq r_{s0}\leq150$ and in HD regime between $0.10\leq r_{s0}\leq0.49$, which follows the respective asymptotic descriptions of electron gas \cite{drummond2004,gellmann1957,loosgill2011}. We perform calculations using reduced temperature $T/T_F=0.02$ so that electron gas remains in a strongly degenerate regime, finite-temperature corrections become negligible and thermal equilibrium $T_e=T_i=T$ is held. Proton mass is considered for ions and range $6.945\times10^{-11}$ to $6.945\times10^{-5}$ is used for dust-loading parameter $h$.

\begin{figure}[!htbp]
\centering    \includegraphics[width=0.95\columnwidth]{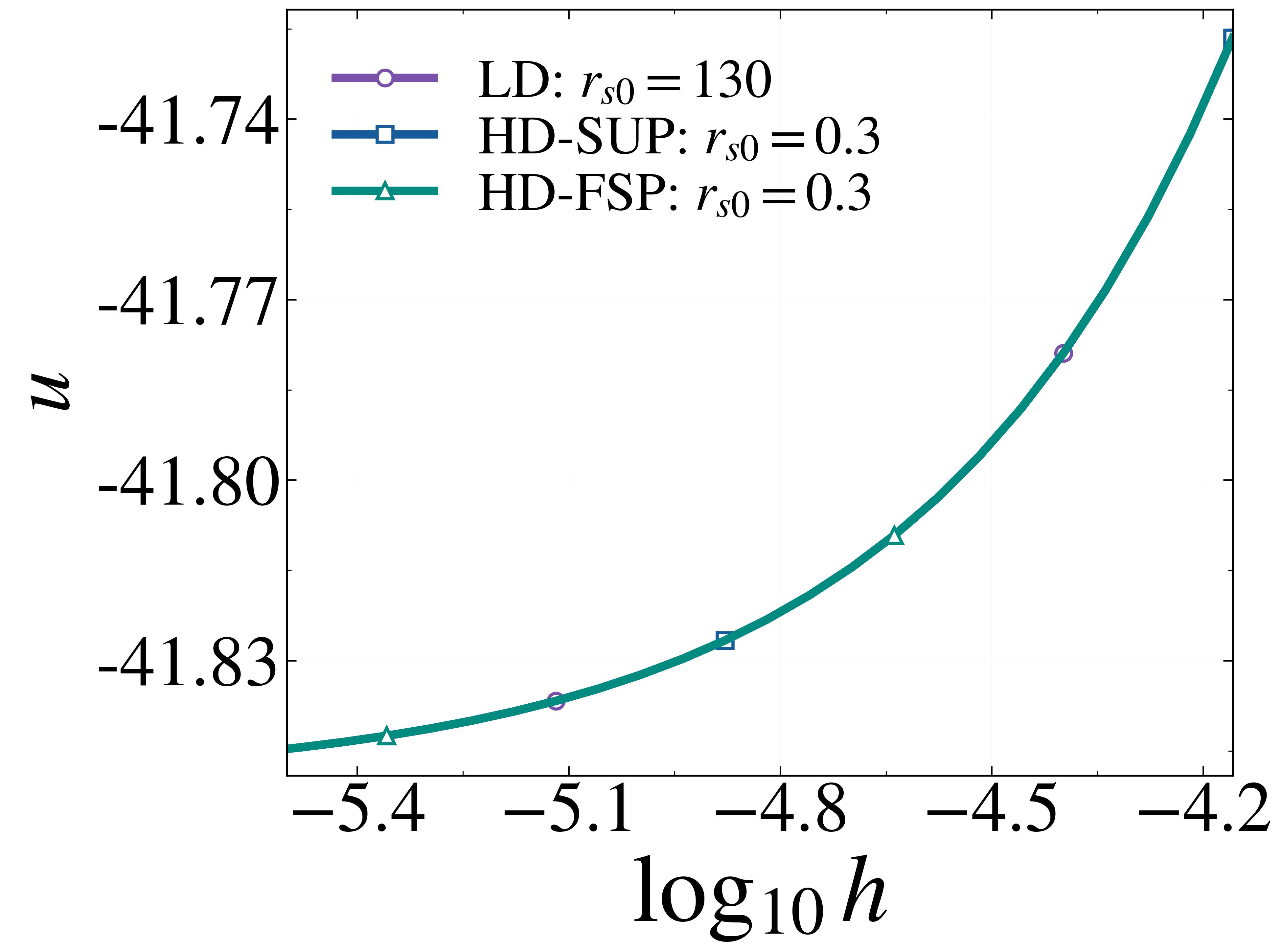}
\caption{Normalized dust-grain potential $u$ dependence on logarithmic dust loading $\log_{10}h$ for low density (LD), High density spin unpolarized (HD-SUP) and High density fully spin polarized (HD-FSP) regimes. The density parameter $r_{s0}$ is different for each case.}
\label{fig:normalized_potential}
\end{figure}

Figure~\ref{fig:normalized_potential} shows dependence of normalized dust-grain potential $u$ on dust-loading parameter $h$. Interesting fact is that three curves overlap being having different electronic densities and exchange-correlation contributions. At small values of $h$, potential is $u\simeq-41.8504$, whereas at $h=6.945\times10^{-5}$ is $-41.7265$. Increase in magnitude of negative grain potential with Dust loading is reported in previous studies \cite{havnes1987,barkan1994,rehman2022}.

The reason behind this overlap can be understood using current-balance equation. In the investigated strongly degenerate regime $\eta\simeq49.98$ and $u-\eta\simeq-92$, and Fermi occupation factor $(1+\exp(u-\eta))^{-1}$ approaches to unity. As a result, current-balance equation reduces to $y(1-u)\simeq B_gn$, where $B_g=\sqrt{m_i/m_e}$. In Dust-free limit, $n=y=1$ giving $u_0=1-B_g\simeq-41.8504$, which agrees with numerical results. Moreover, this relation can be combined with quasi-neutrality condition to get $u=u_0-B_gu_0h+\mathcal{O}(h^2)$, which explains the increase in $u$ with $h$. The leading-order charging response in the current model is independent of electronic equation of state.

\begin{figure}[!htbp]
\centering    \includegraphics[width=0.95\columnwidth]{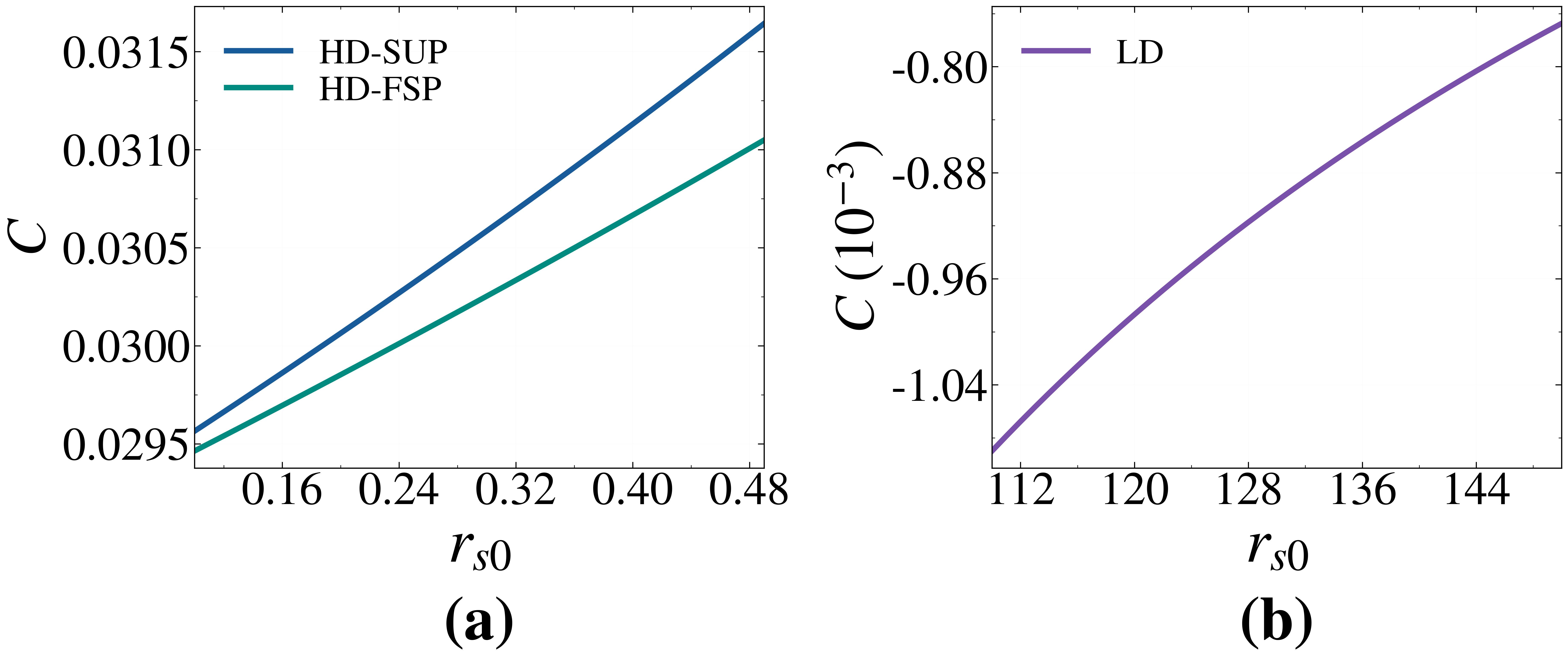}
\caption{Dependence of Charge-compensation coefficient $C=(1-n)/(-hu)$ on density parameter $r_{s0}$ for (a) High density spin unpolarized (HD-SUP), High density fully spin polarized (HD-FSP) and (b) low density (LD) regimes with dust loading $h=6.945\times10^{-5}$.}
\label{fig:charge_compensation}
\end{figure}

We introduce charge-compensation coefficient $C=(1-n)/(-hu)$ to investigate redistribution of electronic charge with Dust charging. This variable $C$ measures contribution of electron depletion in order to compensate negative dust charge. As shown in Fig.~\ref{fig:charge_compensation}(a), $C$ increases with $r_{s0}$ for both HD regimes. For HD-SUP, its range is almost $0.0296$ to $0.0316$, whereas for HD-FSP, it is $0.0295$ to $0.0310$. That is why almost $3\%$ of negative dust charge is compensated by electron depletion, where the largest contribution comes from ion accumulation.

LD regime shows a qualitatively different behavior, as shown in Fig.~\ref{fig:charge_compensation}(b), where $C$ remains negative in all the investigated density interval. This indicates electron accumulation instead of electron depletion. This reversal can be understood by introducing dimensionless electronic stiffness $K_e=(N_0/k_BT)(\partial\mu_e/\partial N_e)$, which is evaluated at $N_e=N_0$. Linearizing Electronic equilibrium, ion Boltzmann distribution and quasi-neutrality relations gives $n-1\simeq hu_0/(1+K_e)$ and ultimately we get $C\simeq(1+K_e)^{-1}$. In HD regime, positive kinetic contribution dominates over electronic stiffness, but in LD regime Wigner-crystal contribution makes this stiffness negative \cite{ceperley1980,drummond2004}. For example, at $r_{s0}=130$, $K_e\simeq-1108.8$, and $C\simeq-9.03\times10^{-4}$, which is very near to numerical result.

\begin{figure}[!htbp]
\centering    \includegraphics[width=0.95\columnwidth]{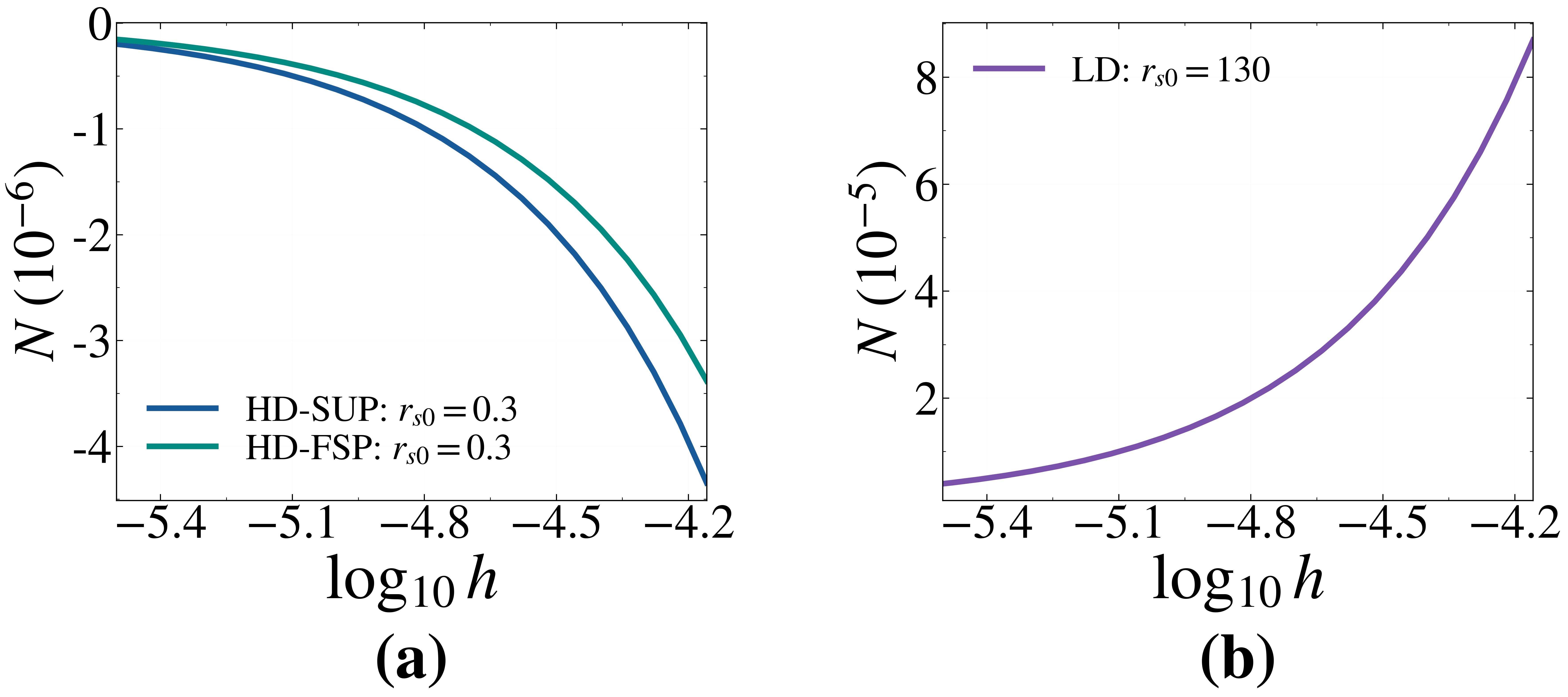}
\caption{Dependence of density correction $N=n_{\rm XC}-n_{\rm kin}$ on logarithmic dust loading $\log_{10}h$ for (a) High density spin unpolarized (HD-SUP), High density fully spin polarized (HD-FSP) and (b) low density (LD) regimes. This arises due to exchange-correlation.}
\label{fig:xc_density}
\end{figure}

The density correction $N=n_{\rm XC}-n_{\rm kin}$ is shown in Fig.~\ref{fig:xc_density}. $N$ is negative in HD regime and its magnitude increases with increasing $h$. At $h=6.945\times10^{-5}$, HD-SUP and HD-FSP corrections are $\simeq-4.34\times10^{-6}$ and $\simeq-3.38\times10^{-6}$ respectively. That is why complete spin polarization decreases the magnitude of density correction almost by $22\%$. LD correction remains positive and reaches to $8.69\times10^{-5}$, which is almost 20 times greater than HD-SUP correction for selected density parameters.

These opposite trends can be directly got from small-$h$ expression $N\simeq hu_0[(1+K_e)^{-1}-(1+K_{\rm kin})^{-1}]$, where $K_{\rm kin}=2T_F/(3T)=33.33$. In HD regime, exchange and correlation decreases positive electronic stiffness, whereas in LD regime, it reverses the sign. Beyond this, we get almost the exponent of $0.999$ by logarithmic fitting of numerical density corrections for all three cases, which supports the analytical prediction $|N|\propto h$. 

\begin{figure}[!htbp]
\centering    \includegraphics[width=0.95\columnwidth]{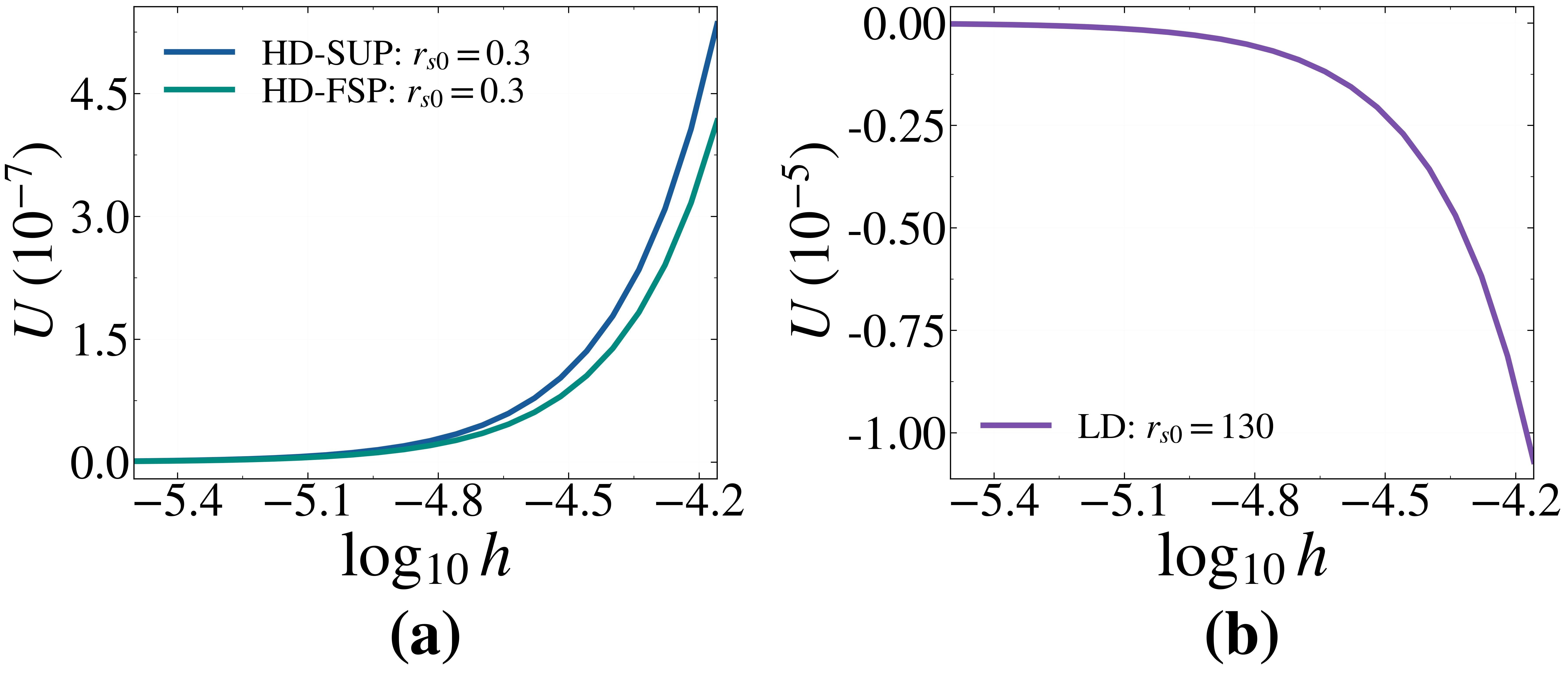}
\caption{Dependence of correction in normalized dust-grain potential $U=u_{\rm XC}-u_{\rm kin}$ on logarithmic dust loading $\log_{10}h$ for (a) High density spin unpolarized (HD-SUP), High density fully spin polarized (HD-FSP) and (b) low density (LD) regimes. This arises due to exchange-correlation.}
\label{fig:xc_charging}
\end{figure}

Figure.~\ref{fig:xc_charging} shows corresponding exchange-correlation correction in normalized grain potential. We see an interesting fact that it exhibits opposite trends corresponding to charging correction Fig.~\ref{fig:xc_density}. In HD regime, we get $U\simeq5.35\times10^{-7}$ and $U\simeq4.16\times10^{-7}$ corrections at the largest value of $h$, whereas LD correction reaches $-1.07\times10^{-5}$.

For small $h$, we get $u(n,h)\simeq u_0-B_gu_0h/n$ then $\partial u/\partial n\simeq B_gu_0h<0$, and ultimately $U\simeq B_gu_0hN$. As $N\propto h$. Logarithmic fitting of Numerical results gives approximately exponent of $1.996$, which agrees with the proportionality $|U|\propto h^2$.

\begin{figure}[!htbp]
\centering    \includegraphics[width=0.95\columnwidth]{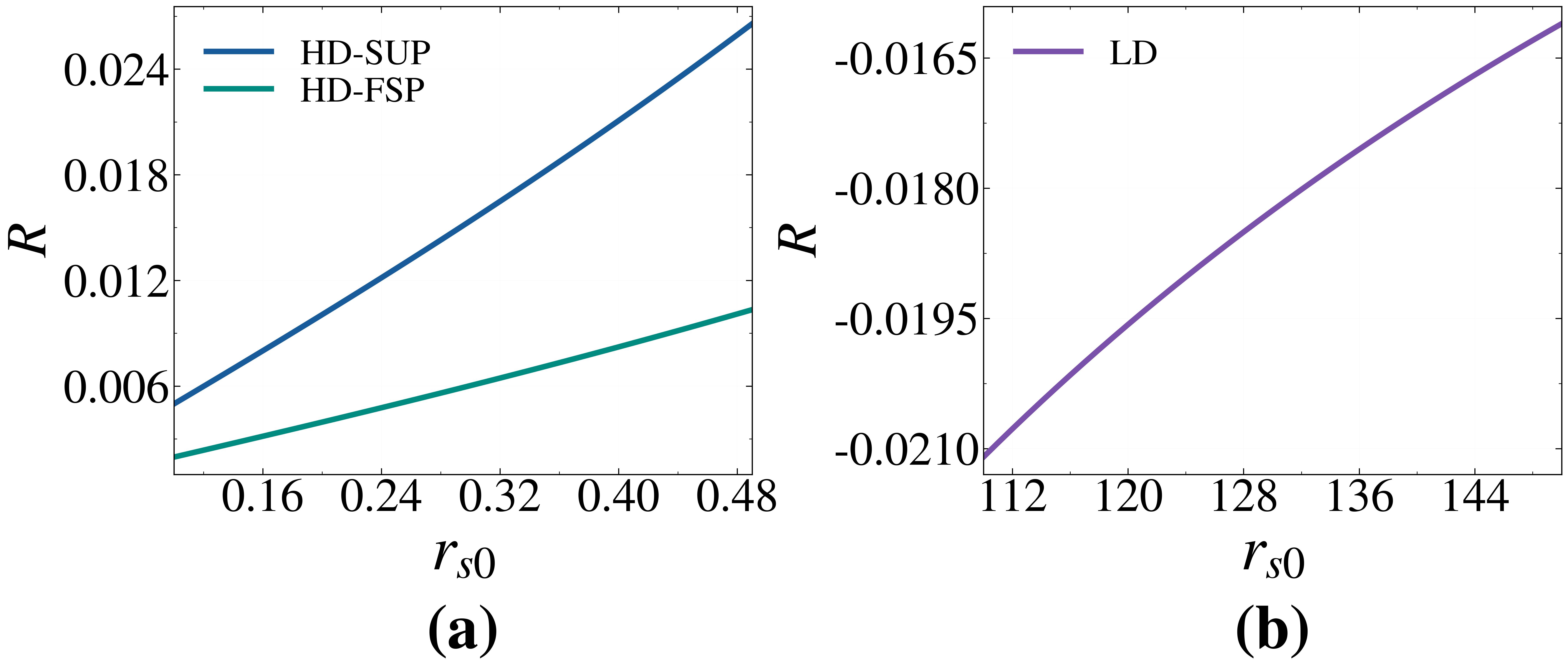}
\caption{Dependence of relative density correction $R=\Delta n_c/\Delta n_x$ (due to correlation) on density parameter $r_{s0}$ for (a) High density spin unpolarized (HD-SUP), High density fully spin polarized (HD-FSP) and (b) low density (LD) regimes at $h=6.945\times10^{-5}$.}    \label{fig:exchange_correlation}
\end{figure}

We define $\Delta n_x=n_x-n_{\rm kin}$ and $\Delta n_c=n_{\rm XC}-n_x$, where $n_x$ represents exchange-only solution. The ratio $R=\Delta n_c/\Delta n_x$ is shown in Fig.~\ref{fig:exchange_correlation}. In HD regime, $R>0$ for both spin configurations and increases with $r_{s0}$. HD-SUP ratio increases $0.0050$ to $0.0266$, whereas corresponding HD-FSP values increases from $0.0020$ to $0.0103$. This is consistent with high-density expansion of electron gas, in which exchange energy scales approximately $r_s^{-1}$, and leading correlation contribution scales $\ln r_s$ \cite{dirac1930,gellmann1957,loosgill2011}.

In LD regime, $R<0$ which indicates that correlation partially compensates the density correction given by formal exchange-only reference. With $r_{s0}$, its magnitude decreases from $0.0211$ to $0.0161$. This behavior indicates that the low density electron gas is strongly correlated \cite{ceperley1980,drummond2004}.

\begin{figure}[!htbp]
\centering    \includegraphics[width=0.95\columnwidth]{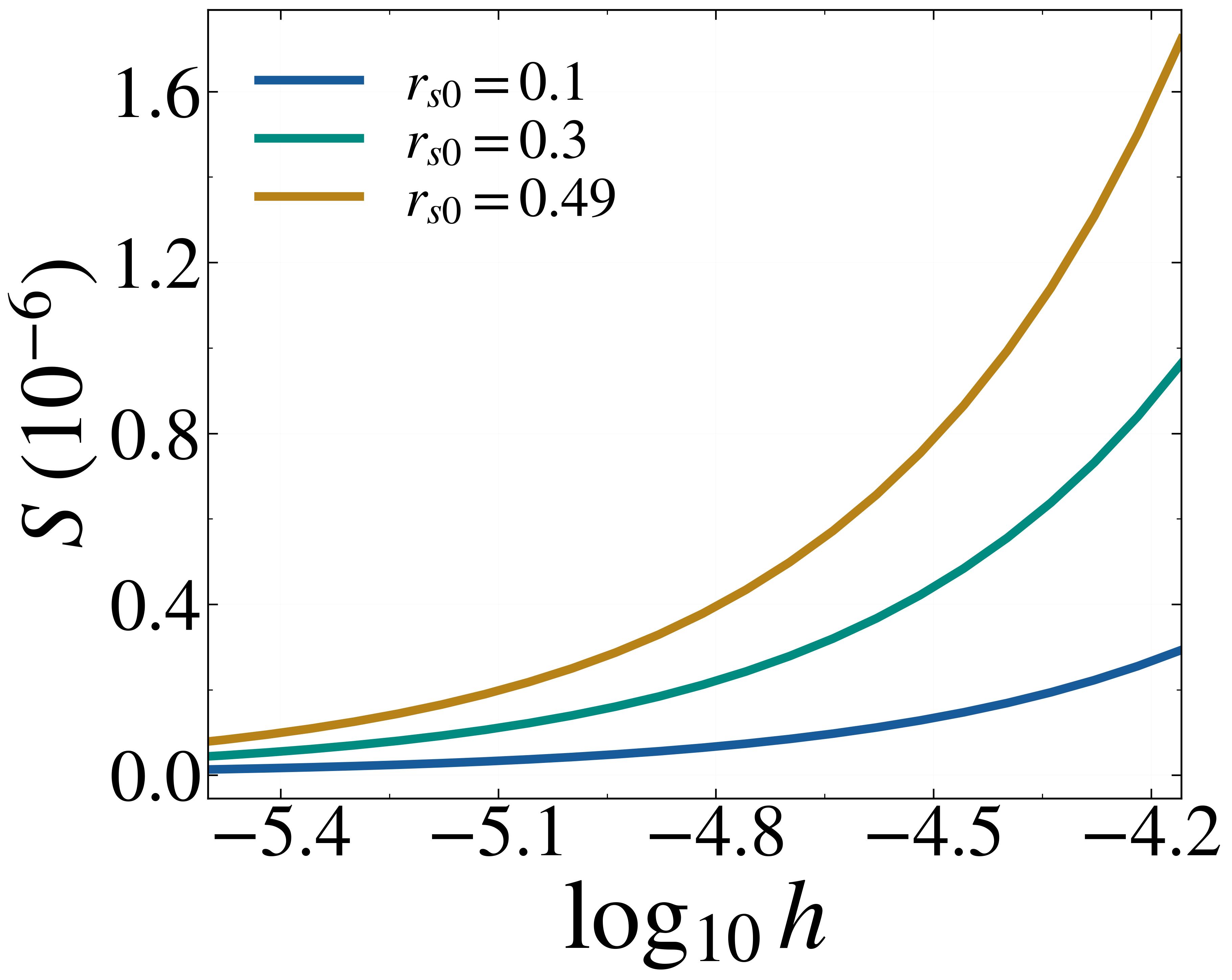}
\caption{Dependence of Spin-dependent electron-density difference $S=n_{\rm FSP}-n_{\rm SUP}$ on logarithmic dust loading $\log_{10}h$ in the high density limit. The representative values of $r_{s0}$ are $r_{s0}=0.1$, $0.3$, $0.49$ and fixed reduced temperature is $T/T_F=0.02$.}
\label{fig:spin_density}
\end{figure}

The effect of Spin polarization is shown in Fig.~\ref{fig:spin_density} where we plot density difference $S=n_{\rm FSP}-n_{\rm SUP}$ for $r_{s0}=0.1$, $0.3$ and $0.49$. $S$ remains positive and increases with $h$. At $h=6.945\times10^{-5}$, for $r_{s0}=0.1$, $0.3$, $0.49$, we get $S\simeq2.93\times10^{-7}$, $9.63\times10^{-7}$ and $1.72\times10^{-6}$, respectively.

At a given total electron density, $E_F^{\rm FSP}=2^{2/3}E_F^{\rm SUP}$ hai, where $\epsilon_x^{\rm FSP}=2^{1/3}\epsilon_x^{\rm SUP}$. That is why at a fixed reduced temperature, relative exchange contribution reduces in fully polarized electron gas. This combination with spin dependence \cite{loosgill2011} of correlation explains large electronic stiffness and low electron depletion in HD-FSP. Moreover, Fig.~\ref{fig:charge_compensation}(a) explains the increasing separation between HD-SUP and HD-FSP curves with increasing $r_{s0}$. We emphasize that this comparison has been done on fixed $T/T_F$.

\begin{figure}[!htbp]
\centering    \includegraphics[width=0.95\columnwidth]{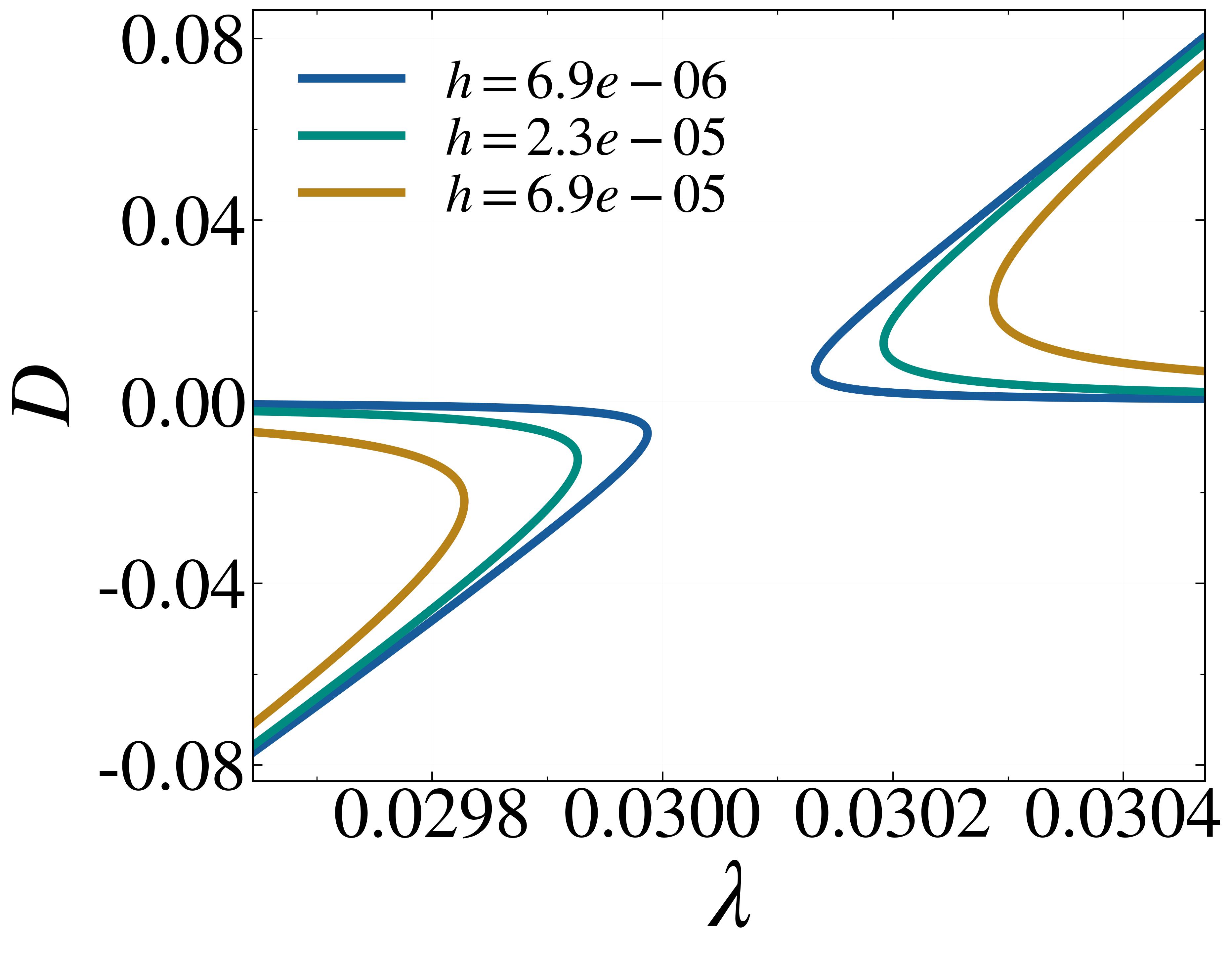}
\caption{The dependence of nonlinear electron-density branches $D=n-1$ on auxiliary exchange-correlation strength $\lambda$ in Low Density limit, when density parameter $r_{s0}=130$.}
\label{fig:ld_branches}
\end{figure}

We introduce an auxiliary parameter $\lambda$ using $\mu_e^{(\lambda)}=E_F+\lambda V_{xc}^{\rm LD}$, such that $\lambda=0$ and $\lambda=1$ represents kinetic-only and full exchange-correlation descriptions, respectively.

In figure~\ref{fig:ld_branches}, near $\lambda\simeq0.0301$, we show nonlinear density branches. We observe two sets of solutions, which are characterized by negative and positive values of $D=n-1$. Both sets exhibit turning points with their positions dependent upon $h$. This structure can be understood by linearized density response $D\simeq hu_0/(1+K_{\rm kin}+\lambda K_{\rm XC})$, with $K_{\rm XC}=K_e-K_{\rm kin}$. Denominator approaches to zero at $\lambda_c=-(1+K_{\rm kin})/K_{\rm XC}$, which gives $\lambda_c\simeq0.030060$ for $r_{s0}=130$. The linear approximation is not valid near this value and the nonlinear density dependence produces the turning points observed in Fig.~\ref{fig:ld_branches}.

\begin{figure}[!htbp]
\centering    \includegraphics[width=0.95\columnwidth]{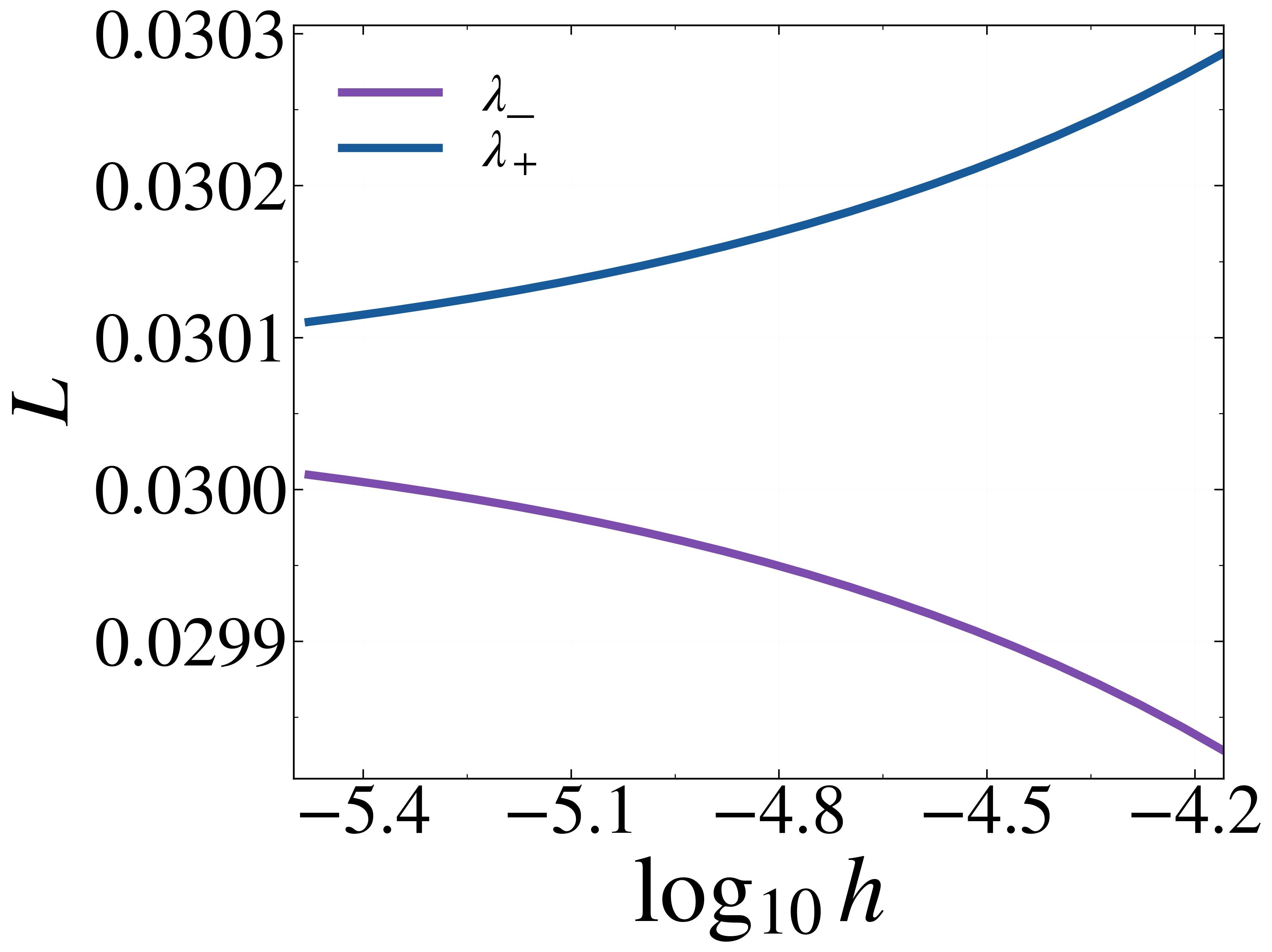}
\caption{The position of lower and upper nonlinear folds $L=\lambda_{\pm}$ with respect to logarithmic loading $\log_{10}h$, when $r_{s0}=130$.}
\label{fig:fold_positions}
\end{figure}

The evolution of both fold positions is shown in Fig.~\ref{fig:fold_positions}. Lower fold $\lambda_-$ shifts towards smaller values with increasing $h$, whereas upper fold $\lambda_+$ shifts towards larger values. The corresponding separation $\Delta\lambda=\lambda_+-\lambda_-$ increases from $1.01\times10^{-4}$ to $4.59\times10^{-4}$ in the displayed interval, whereas their midpoint lies near to $\lambda_c$. By expanding nonlinear equilibrium relation near $D=0$ and $\lambda=\lambda_c$, we get local form $\lambda-\lambda_c\simeq\mathcal{A}D+\mathcal{B}h/D$, where $\mathcal{A}$ and $\mathcal{B}$ are positive coefficients which are determined from derivatives and dust-free potential of electronic equation of state. By applying fold condition, $\lambda_{\pm}-\lambda_c\simeq\pm2\sqrt{\mathcal{A}\mathcal{B}h}$ and as a result $\Delta\lambda\propto h^{1/2}$. The $4.56$ increase in fold separation agrees with numerical results. Is tarah Figs.~\ref{fig:xc_density} aur \ref{fig:xc_charging} mein identify ki gayi linear density aur quadratic charging corrections ke ilawa, As a result, this auxiliary nonlinear model also exhibits the square root dependence of fold separation on dust loading along with linear and quadratic charging in Figs.~\ref{fig:xc_density} and \ref{fig:xc_charging}.

Collectively, this study identify density aur charging responses associated with different exchange-correlation regimes and extend the investigation of dust-potential variations in Refs.~\cite{havnes1987,barkan1994,rehman2022}. The overall variation of $u$ with increasing-dust-loading branch ki overall variation is qualitatively consistent with Rehman \textit{et al.} \cite{rehman2022}. Our calculations show that opposite electronic density corrections can be present along with identical normalized grain potentials, and there is a clear difference in their respective dependence on dust loading.

\section{Conclusion}
\label{sec:conclusion}

In quantum dusty plasmas, electronic interactions should be considered for understanding dust-grain charging, especially in those density regimes where kinetic-only descriptions do not represent electronic response completely. For this purpose, we investigated the effects of exchange, correlation and spin polarization in low-density and high-density regimes. Our results show that almost similar normalized dust potential can be present with different electronic density responses. In High-density regime, electron depletion and in low-density regime, electron accumulation is attached to electronic stiffness at its physical origin. The $h$ and $h^2$ dependence of density and charging corrections, respectively shows that electron density is more sensitive quantity for electronic interactions than dust potential. Moreover, spin polarization weakens this response and auxiliary exchange-correlation strength provides nonlinear fold structure, with a separation proportional to $h^{1/2}$. These results show that complete electronic behavior of quantum dusty plasma cannot be understood only by dust potential. The present study provides a foundation for developing more comprehensive theoretical models of charge redistribution and grain charging in dense astrophysical plasmas and quantum dusty-plasma systems.

\end{document}